\documentclass[twocolumn,aps,prx,superscriptaddress,floatfix,raggedbottom]{revtex4-2}

\usepackage{amsmath,amssymb,bm,graphicx,color,multirow,array,verbatim,tabularx,placeins}
\usepackage[colorlinks,linkcolor=blue,citecolor=blue,urlcolor=blue]{hyperref}
\usepackage{orcidlink}

\begin{document}

\title{Interstitial Fe tuned electronic and magnetic landscape of \texorpdfstring{Fe$_{1+\delta}$Se}{Fe(1+delta)Se}}

\author{Jing Jiang\orcidlink{0009-0007-2225-0368}}
\affiliation{Key Laboratory of Quantum State Construction and Manipulation (Ministry of Education), School of Physics, Renmin University of China, Beijing 100872, China}
\author{Yu-Qi Wang\orcidlink{0009-0007-4613-7052}}
\affiliation{Key Laboratory of Quantum State Construction and Manipulation (Ministry of Education), School of Physics, Renmin University of China, Beijing 100872, China}
\author{Jun Fan\orcidlink{0009-0008-5087-6648}}
\affiliation{Key Laboratory of Quantum State Construction and Manipulation (Ministry of Education), School of Physics, Renmin University of China, Beijing 100872, China}
\author{Zi-Feng Pan\orcidlink{0009-0008-0877-4875}}
\affiliation{Key Laboratory of Quantum State Construction and Manipulation (Ministry of Education), School of Physics, Renmin University of China, Beijing 100872, China}
\author{Zhong-Yi Lu\orcidlink{0000-0001-8866-3180}}
\email{zlu@ruc.edu.cn}
\affiliation{Key Laboratory of Quantum State Construction and Manipulation (Ministry of Education), School of Physics, Renmin University of China, Beijing 100872, China}
\affiliation{Hefei National Laboratory, Hefei 230088, China}
\author{Kai Liu\orcidlink{0000-0001-6216-333X}}
\email{kliu@ruc.edu.cn}
\affiliation{Key Laboratory of Quantum State Construction and Manipulation (Ministry of Education), School of Physics, Renmin University of China, Beijing 100872, China}

\date{\today}

\begin{abstract}
A recent experiment has reported ambient-pressure superconductivity at 30 K in Fe$_{1.11}$Se [\href{https://pubs.acs.org/jacsat/article/148/6/6695/5085662/Superconductivity-of-30-4-K-and-Its-Reemergence}{M. Yang \textit{et al.}, J. Am. Chem. Soc. \textbf{148}, 6695 (2026)}], challenging the conventional viewpoint that even a small amount of excess Fe (as little as 3\%) is sufficient to suppress the superconductivity in bulk FeSe. To provide a microscopic basis for understanding the relationship between interstitial Fe concentration and superconductivity in Fe$_{1+\delta}$Se, we systematically investigate its electronic and magnetic structures for $\delta = 0$, 0.0625, 0.1250, and 0.1875 via a closed-loop workflow combining density functional theory (DFT) and an effective Heisenberg spin model, in which the DFT-parameterized model enumerates candidate magnetic configurations prior to DFT verification. This approach uncovers a previously unidentified mixed-dimer antiferromagnetic (AFM) state and reveals pronounced AFM fluctuations near $\delta = 0.16$, where the uniformly oriented dimer AFM state has almost degenerate energy with the mixed state of randomly orthogonal dimer configurations, potentially suppressing the nematic phase in Fe$_{1+\delta}$Se. Furthermore, apart from donating electrons to the FeSe layers, interstitial Fe induces an orbital-selective enhancement of the $d_{xy}$ density of states and an emergent $d_{z^2}$ spectral weight near the Fermi level. These findings suggest that at higher concentrations, the interstitial-Fe-promoted magnetic transition and Fermi surface reconstruction may be closely associated with the high-$T_{\mathrm{c}}$ superconductivity in Fe$_{1.11}$Se. Our work indicates that depending on the concentration, interstitial Fe could act as a pair-breaking impurity or a multifunctional modulator that simultaneously governs the AFM fluctuations and the electronic structure, thereby advancing the understanding of superconductivity in iron chalcogenides with excess Fe. This DFT--spin-model framework also establishes an efficient paradigm for rapidly exploring complex magnetic landscapes and discovering novel low-energy magnetic states in quantum materials.
\end{abstract}

\maketitle

\section{Introduction}

Iron-based superconductors (IBSs) have attracted extensive interest over the past two decades, owing to their multi-orbital electronic structures \cite{ref1,ref2,ref3}, unconventional superconducting pairing \cite{ref4,ref5,ref6}, and the close interplay of magnetism, nematicity, and superconductivity \cite{ref7,ref8,ref9}. Among the IBSs, the 11-type Fe$Ch$ ($Ch$ = S, Se, and Te) compounds stand out for their structural simplicity and pronounced two-dimensional character \cite{ref10,ref11,ref12,ref13,ref14}. FeSe, the most studied member of this family, shows superconductivity at $T_{\mathrm{c}} \sim 8$ K under ambient pressure \cite{ref10}, increasing to 37 K under hydrostatic pressure \cite{ref15,ref16,ref17}. Beyond pressure, multiple strategies have been employed to enhance superconductivity in FeSe-based systems, including carrier doping via chemical intercalation \cite{ref18,ref19,ref20}, alkali-metal surface deposition \cite{ref21,ref22}, or ionic-liquid gating \cite{ref23,ref24}. Notably, K-intercalated FeSe with excess Fe hosts a minority high-$T_{\mathrm{c}}$ phase ($\sim$44 K) coexisting with the conventional $\sim$30 K phase \cite{ref25}. Alternatively, interface and dimensionality engineering provide another route to enhance superconductivity. Single-unit-cell FeSe films grown on SrTiO$_3$ (STO) exhibit remarkably large superconducting gaps of 15--20 meV \cite{ref26,ref27,ref28,ref29}, which are widely attributed to interfacial electron transfer and coupling between FeSe electrons and STO phonons \cite{ref30,ref31}. Furthermore, chalcogen-site substitution provides an effective way to tune superconductivity, as shown in FeSe$_{1-x}$Te$_x$, where Te doping suppresses nematic order and yields an optimal $T_{\mathrm{c}}$ of 14 K near $x = 0.5$ \cite{ref32,ref33,ref34}. Thus, these diverse approaches demonstrate the high tunability of FeSe and reflect the coupled roles of multiple degrees of freedom in its superconductivity.

Despite the remarkable $T_{\mathrm{c}}$ enhancement achieved in FeSe-based systems, superconductivity in FeSe is extremely sensitive to even small deviations from stoichiometry, particularly the presence of excess Fe. Fe$_{1.03}$Se exhibits no detectable superconducting transition down to 0.6 K, whereas nearly stoichiometric Fe$_{1.01}$Se shows bulk superconductivity near 8.5 K \cite{ref35}. This strong sensitivity to excess Fe persists throughout the Fe$_{1+\delta}$Se$_{1-x}$Te$_x$ series, where even a small concentration of interstitial Fe stabilizes bicollinear antiferromagnetic (BiAFM) correlations, suppresses bulk superconductivity, and can induce spin-glass behavior or coexistence of magnetic order and superconductivity \cite{ref36,ref37,ref38}. Consequently, variations in interstitial Fe content largely account for the discrepancies among previously reported phase diagrams \cite{ref36,ref37,ref38,ref39}. Recent studies have demonstrated that interstitial Fe strongly governs the magnetic and superconducting properties of stoichiometric FeTe films \cite{ref40,ref41}. In strained FeTe films grown on STO substrates, Te vapor annealing reduces the interstitial Fe concentration, suppresses the long-range BiAFM order, and induces superconductivity with a $T_{\mathrm{c}}$ exceeding 10 K \cite{ref41}. DFT calculations reveal that interstitial Fe acts as an electron donor, contributing approximately one electron per excess Fe atom while carrying a substantial local magnetic moment of $\sim$2.4~$\mu_{\mathrm{B}}$ \cite{ref41,ref42}. These moments are expected to serve as magnetic pair-breaking centers and thereby suppress superconductivity \cite{ref42}. Meanwhile, the electron doping and magnetic exchange coupling between interstitial and in-plane Fe atoms stabilize the BiAFM order in FeTe \cite{ref40}. Overall, these findings demonstrate the detrimental effects of interstitial Fe on superconductivity in 11-type IBSs.

However, recent experiments have revealed a more complex interplay between excess Fe and superconductivity in IBSs, challenging the conventional viewpoint that interstitial Fe is invariably detrimental \cite{ref43,ref44,ref45}. In superconducting monolayer FeSe/STO films, an excess-Fe content of at least 20\% was inferred from the formation of second-layer FeSe islands following post-deposition Se treatment, although the crystallographic location of the excess Fe remains unidentified \cite{ref43}. More recently, Fe$_{1.22}$Te nanosheets grown by chemical vapor deposition (CVD) were shown to undergo a superconducting transition with an onset temperature at 11.9 K, accompanied by a finite residual-resistance tail \cite{ref44}. Most notably, bulk Fe$_{1.11}$Se single crystals hosting $\sim$11\% interstitial Fe were synthesized via a hydrothermal ion-exchange and deintercalation route \cite{ref45}. These crystals exhibit bulk superconductivity at $T_{\mathrm{c}} = 30.4$ K, far exceeding $\sim$8 K in stoichiometric FeSe. In this system, interstitial Fe was proposed to serve as a relatively benign electron dopant that suppresses nematic order and promotes superconductivity \cite{ref45}. These results indicate that interstitial Fe acts as an active tuning parameter rather than merely a pair-breaking impurity. Clarifying how interstitial Fe couples to the FeSe layers is therefore essential for understanding and tuning superconductivity in 11-type IBSs.

In this work, we systematically investigate the electronic and magnetic structures of Fe$_{1+\delta}$Se at various interstitial Fe concentrations ($\delta = 0$, 0.0625, 0.1250, 0.1875) by combining DFT calculations and an effective Heisenberg spin model. We designed a specific workflow to search for the low-energy magnetic states in Fe$_{1+\delta}$Se at different $\delta$ values. We find that heavy interstitial Fe doping can drive a transition of the lowest-energy state from dimer AFM to a mixed-dimer AFM state, triggering an orbital-selective Fermi surface reconstruction characterized by enhanced $d_{xy}$ and emergent $d_{z^2}$ weights near $E_{\mathrm{F}}$, alongside the suppression of nematic order. These cooperative effects offer a viable mechanism to counteract the conventional pair-breaking role of interstitial Fe. Our results provide a microscopic perspective on how interstitial Fe governs the magnetic and electronic structures underlying superconductivity in 11-type iron chalcogenides.

\section{Methods}

To study the crystal, electronic, and magnetic properties of Fe$_{1+\delta}$Se ($\delta = 0$, 0.0625, 0.1250, 0.1875), fully spin-polarized DFT calculations were performed with the projector augmented wave (PAW) method \cite{ref46} as implemented in the VASP package \cite{ref47,ref48,ref49}. The generalized gradient approximation (GGA) of Perdew-Burke-Ernzerhof type was adopted for the exchange-correlation functional \cite{ref50}. A plane-wave kinetic energy cutoff of 450 eV was employed. The experimental lattice constants were utilized for pristine FeSe ($a = b = 3.77$~\AA) \cite{ref35} and Fe$_{1+\delta}$Se ($a = b = 3.80$~\AA) \cite{ref45}, respectively. The DFT-D3 method was used to account for the van der Waals interaction in the layered materials \cite{ref51}. A $6 \times 6 \times 8$ Monkhorst-Pack $\mathbf{k}$-point mesh \cite{ref52} was adopted to sample the Brillouin zone (BZ) of the $2\sqrt{2}\times 2\sqrt{2}\times 1$ supercell and the Gaussian smearing method with a width of 0.05 eV was used for the Fermi-surface broadening. All internal atomic positions were fully optimized until the residual force on each atom fell below 0.01 eV/\AA. The energy convergence criterion was set to $10^{-6}$ eV.

\section{Results}

\begin{figure*}[t]
	\centering
	\includegraphics[width=0.96\textwidth]{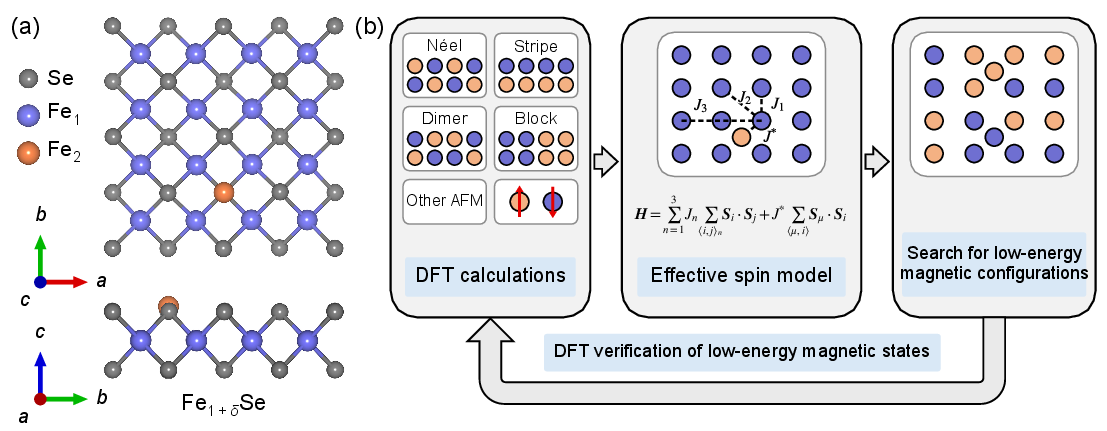}
	\caption{Crystal structure of Fe$_{1+\delta}$Se and workflow for identifying low-energy magnetic states. (a) Top and side views of the $2\sqrt{2}\times 2\sqrt{2}\times 1$ supercell. Se atoms, in-plane Fe$_1$ atoms, and interstitial Fe$_2$ atoms are denoted by gray, blue, and orange spheres, respectively. (b) Workflow of the DFT--spin-model searching approach. DFT energies of representative antiferromagnetic configurations, including N\'eel, stripe, dimer, and block AFM states, are used to parameterize an effective Heisenberg spin model. The resulting model is employed to search for low-energy magnetic configurations, which are subsequently verified by DFT calculations.}
	\label{fig:1}
\end{figure*}

Figure~\ref{fig:1}(a) shows the top and side views of Fe$_{1+\delta}$Se in a $2\sqrt{2}\times 2\sqrt{2}\times 1$ supercell. In the tetragonal $P4/nmm$ structure, the in-plane Fe atoms (Fe$_1$) occupy the Wyckoff $2b$ sites and form a square lattice sandwiched between two Se layers ($2c$ sites), while the interstitial Fe atoms (Fe$_2$) are randomly distributed and partially occupy interlayer Wyckoff $2c$ sites near the Se planes \cite{ref45}. The introduction of interstitial Fe$_2$ has been reported to drive a transition from bicollinear AFM order to incommensurate magnetic order in Fe$_{1+y}$Te \cite{ref13}, whereas its impact on the magnetic properties of Fe$_{1+\delta}$Se remains unknown. To address this point, we designed a workflow to search for low-energy magnetic states of Fe$_{1+\delta}$Se with different interstitial Fe$_2$ concentrations by combining DFT calculations with an effective Heisenberg spin model [as shown in Fig.~\ref{fig:1}(b)]. This workflow consists of four main steps: (\textit{i}) calculating the energies of several typical AFM configurations via DFT; (\textit{ii}) constructing a $J_1$-$J_2$-$J_3$-$J^*$ effective Heisenberg model and extracting the effective exchange parameters $J$ via the energy mapping method. Here, $J_1$, $J_2$, and $J_3$ respectively represent the nearest-neighbor, next-nearest-neighbor, and third-nearest-neighbor magnetic exchange interactions between in-plane Fe$_1$ atoms, while $J^*$ denotes the interaction between the interstitial Fe$_2$ and adjacent in-plane Fe$_1$ atoms [the middle panel of Fig.~\ref{fig:1}(b)]; (\textit{iii}) enumerating all possible magnetic configurations within a finite-size supercell using the effective Heisenberg model to identify the low-energy magnetic configurations at various Fe$_2$ concentrations; and (\textit{iv}) verifying these low-energy magnetic configurations via DFT calculations to determine the magnetic landscape of Fe$_{1+\delta}$Se at different $\delta$ values.

\begin{figure*}[t]
	\centering
	\includegraphics[width=0.96\textwidth]{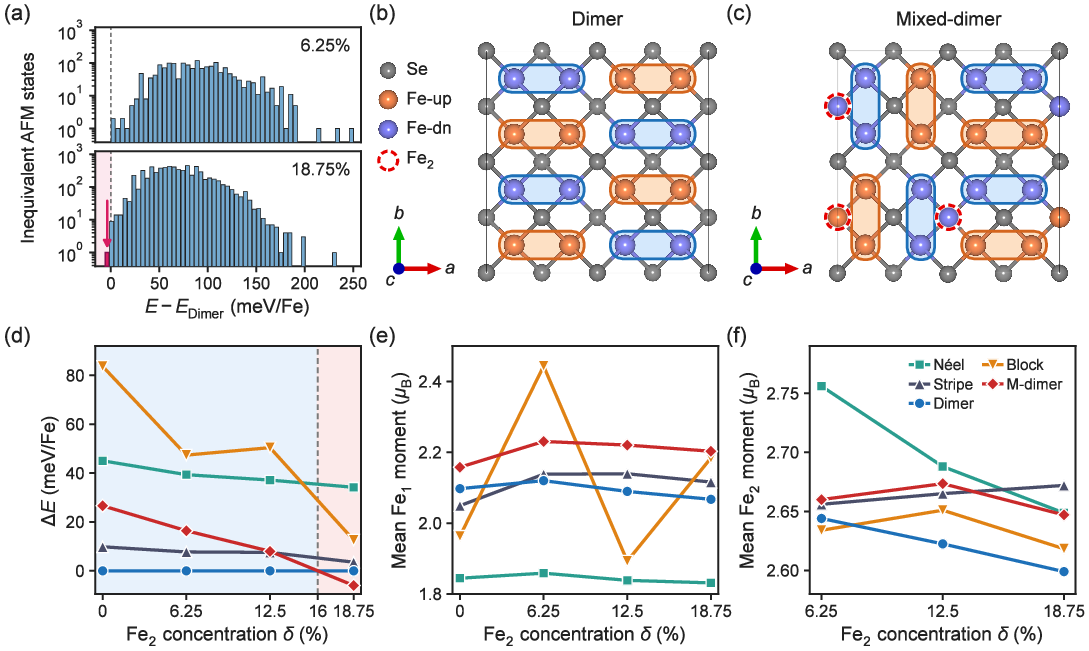}
	\caption{Interstitial-Fe$_2$-dependent evolution of antiferromagnetic states in Fe$_{1+\delta}$Se. (a) Energy histograms of symmetry-inequivalent AFM configurations identified by searching the $J_1$-$J_2$-$J_3$-$J^*$ Heisenberg spin model at Fe$_2$ concentrations of 6.25\% and 18.75\% in a $2\sqrt{2}\times 2\sqrt{2}\times 1$ supercell. Energies are referenced to the dimer AFM state (in units of meV/Fe). Counts per energy bin are shown on a logarithmic scale. At 18.75\% concentration, the mixed-dimer configuration is identified as the lowest-energy AFM state (magenta bar), accompanied by a proliferation of low-energy states. (b, c) Schematic spin arrangements of (b) the dimer state and (c) the mixed-dimer state. Gray spheres denote Se atoms, whereas orange and blue spheres represent spin-up and spin-down Fe atoms, respectively; red dashed circles indicate the positions of interstitial Fe$_2$ atoms. (d) Relative DFT energies of the N\'eel, stripe, dimer, block, and mixed-dimer (M-dimer) states as functions of interstitial Fe$_2$ concentration. (e) Corresponding mean magnetic moments of the in-plane Fe$_1$ atoms and (f) those of the interstitial Fe$_2$ atoms.}
	\label{fig:2}
\end{figure*}

We first adopted N\'eel, stripe, dimer, and two inequivalent block AFM configurations at $\delta = 0.0625$ (Fig.~\ref{fig:A1}) to extract an initial set of effective exchange interaction parameters $J$ ($J_1 = 45.42$, $J_2 = 26.91$, $J_3 = 6.25$, and $J^* = -31.01$~meV/$S^2$; see Appendix~\ref{app:B}). Assuming these initial exchange parameters vary weakly with doping, we searched all interstitial Fe$_2$ concentrations and uncovered a magnetic transition from the dimer AFM state to the mixed-dimer AFM state at high doping (Fig.~\ref{fig:B2}). Because the block AFM state exhibits pronounced magnetic moment variations across $\delta$ [see Fig.~\ref{fig:2}(e)], we replaced it with the mixed-dimer state (Fig.~\ref{fig:B1}) to more accurately calculate the exchange parameters $J$ across all $\delta$ values by DFT. As summarized in Table~\ref{tab:1}, the value of $J^*$ is comparable to that of $J_2$, indicating a strong magnetic exchange interaction between the interstitial Fe$_2$ and the in-plane Fe$_1$ atoms. The extracted $J$ values remain almost constant at low doping levels of Fe$_2$, whereas at 18.75\% concentration, the in-plane exchange interactions $J_1$, $J_2$, and $J_3$ are moderately reduced while $J^*$ is slightly enhanced. This implies that higher interstitial Fe$_2$ doping could substantially influence the magnetic properties of Fe$_{1+\delta}$Se.

\begin{table}[b]
	\caption{The magnetic exchange interaction parameters $J_1$, $J_2$, $J_3$, and $J^*$ (in units of meV/$S^2$) as functions of the interstitial Fe concentration ($\delta$) in Fe$_{1+\delta}$Se. Here $S$ represents the Fe local moment.}
	\label{tab:1}
	\begin{ruledtabular}
		\begin{tabular}{ccccc}
			$\delta$ (\%) & $J_1$ & $J_2$ & $J_3$ & $J^*$ \\
			\colrule
			0.00  & 62.06 & 35.43 & 6.86 & --- \\
			6.25  & 61.89 & 35.14 & 6.25 & $-37.23$ \\
			12.50 & 63.16 & 35.74 & 6.29 & $-36.79$ \\
			18.75 & 54.29 & 31.69 & 5.60 & $-39.63$ \\
		\end{tabular}
	\end{ruledtabular}
\end{table}

Figure~\ref{fig:2}(a) shows the energy histograms obtained by enumerating AFM configurations in a $2\sqrt{2}\times 2\sqrt{2}\times 1$ supercell using the effective Heisenberg spin model at Fe$_2$ concentrations of 6.25\% and 18.75\%. The energies are given relative to the dimer AFM state, and the number of symmetry-inequivalent configurations is plotted on a logarithmic scale. At low Fe$_2$ doping level (6.25\%), the dimer AFM state [Fig.~\ref{fig:2}(a)] remains the lowest-energy configuration, consistent with previous calculations for pristine FeSe \cite{ref53,ref54}. Interestingly, at higher Fe$_2$ concentration (18.75\%), a competing AFM state, with its 16 degenerate configurations shown in Fig.~\ref{fig:B3}, emerges with energy lower than that of the dimer AFM state [Fig.~\ref{fig:2}(a)]. These results are further confirmed by our DFT energy calculations [Fig.~\ref{fig:2}(d)]. Figures~\ref{fig:2}(b) and \ref{fig:2}(c) show the schematic illustrations of the dimer AFM state and the newly discovered lowest-energy AFM state at high Fe$_2$ concentrations, respectively. We term this new state the ``mixed-dimer state'', which is formed by a combination of mutually perpendicular Fe spin dimers. As shown in Fig.~\ref{fig:2}(c), the interstitial Fe$_2$ atom locally reorients the magnetic moments of the surrounding in-plane Fe$_1$ atoms, such that the moments of its three nearest in-plane Fe$_1$ neighbors align parallel to its own moment. The resulting local spin motif of Fe$_1$ atoms resembles that of the BiAFM state \cite{ref13,ref55}. However, rather than stabilizing a BiAFM phase, the interstitial Fe disrupts the uniform orientation of the dimer AFM state and promotes the local coexistence of two mutually perpendicular dimer orientations, forming the energetically favorable mixed-dimer state shown in Fig.~\ref{fig:2}(c). A detailed discussion on the influence of interstitial Fe on the energies of different magnetic configurations will be provided in Appendix~\ref{app:B}.

Identifying the critical interstitial Fe concentration for this magnetic transition is essential for understanding the experimentally observed enhancement of superconductivity in Fe$_{1.11}$Se. Figure~\ref{fig:2}(d) presents the DFT-calculated energies of the N\'eel, stripe, dimer, block, and mixed-dimer states as functions of the interstitial Fe concentration. With increasing Fe$_2$ content, the energy of the mixed-dimer state decreases rapidly and crosses that of the dimer state at around $\delta = 0.16$. Above this critical concentration, the mixed-dimer state becomes the lowest-energy state, marking a magnetic transition from dimer to mixed-dimer state in Fe$_{1+\delta}$Se. Near this crossover, the dimer and mixed-dimer states are nearly degenerate in energy, and the resulting magnetic competition may generate strong AFM spin fluctuations that are favorable for the enhanced superconductivity in Fe$_{1+\delta}$Se. This scenario is reminiscent of pristine FeSe, for which theoretical studies have proposed that fluctuations between competing dimer and trimer AFM states may promote superconducting pairing \cite{ref54}. Meanwhile, the energy of the single-stripe AFM state decreases relative to the dimer state with increasing Fe$_2$ concentration (see Appendix~\ref{app:B} for detailed discussions), bringing it closer to the competing dimer and mixed-dimer states around the crossover ($\delta \approx 0.16$). Although it remains energetically higher than the lowest-energy state across the entire doping range, its reduced energy separation near the transition further enhances magnetic frustration among competing AFM states in Fe$_{1+\delta}$Se. Notably, for all magnetic configurations considered, the interstitial Fe$_2$ atom consistently carries a larger local magnetic moment ($\sim$2.6~$\mu_{\mathrm{B}}$) than the in-plane Fe$_1$ atoms ($\sim$2.1~$\mu_{\mathrm{B}}$), suggesting that the $3d$ states of interstitial Fe are more localized [Figs.~\ref{fig:2}(e) and \ref{fig:2}(f)]. Overall, the calculated critical concentration for the magnetic transition ($\delta = 0.16$) is comparable to the experimental interstitial Fe content of Fe$_{1.11}$Se ($\delta = 0.11$), and our results offer a possible magnetic perspective on the unusually high $T_{\mathrm{c}}$ reported for Fe$_{1.11}$Se with a large amount of excess Fe.

\begin{figure}[tbp]
	\centering
	\includegraphics[width=\columnwidth]{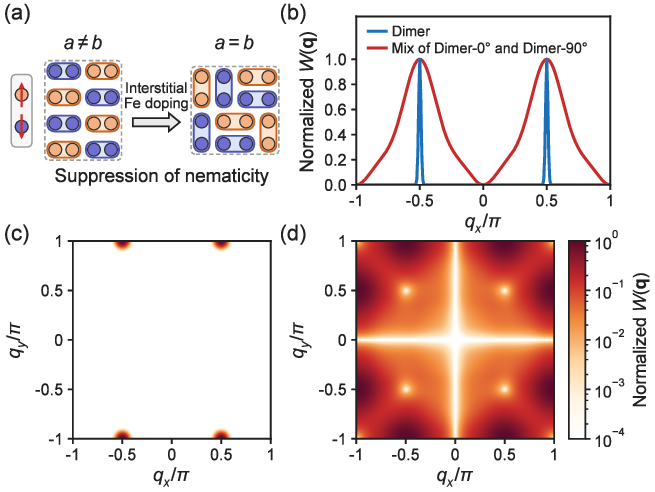}
	\caption{Interstitial-Fe-induced disorder of in-plane Fe-spin dimer orientations suppresses nematic order and long-range AFM order of Fe$_{1+\delta}$Se. (a) Schematic illustration of the suppression of nematic order. A uniformly oriented dimer state breaks the in-plane rotational symmetry ($a \neq b$), whereas a random mixture of dimer-0$^\circ$ and dimer-90$^\circ$ configurations restores the equivalence of the two in-plane directions on average ($a = b$), thereby suppressing the nematic order. (b) Line cuts of the normalized scattering intensity $W(\bm{q})$ along $q_y = \pi$ for the long-range dimer AFM state (blue line) and the random mixture of dimer-0$^\circ$ and dimer-90$^\circ$ configurations (red line). The latter was obtained by averaging $6 \times 10^6$ configurations on a $256 \times 256$ Fe lattice. The sharp peaks at $q_x = \pm \pi/2$ in the dimer AFM state become substantially broadened in the mixed state, consistent with the suppression of long-range dimer AFM order. Simulated scattering-intensity maps for (c) the perfectly ordered dimer state and (d) the random mixture of dimer-0$^\circ$ and dimer-90$^\circ$ configurations. The replacement of sharp scattering peaks by broadened diffuse features further demonstrates the loss of long-range AFM order.}
	\label{fig:3}
\end{figure}

Apart from superconductivity, FeSe exhibits nematicity below 90 K, where its microscopic origin remains under debate, with orbital-driven \cite{ref56}, spin-driven \cite{ref9,ref54}, and unidirectional nematic bond-order \cite{ref57} scenarios having been proposed. In contrast, no nematic order has been experimentally observed in Fe$_{1.11}$Se \cite{ref45}. We propose that the interstitial-Fe-induced magnetic transition may suppress nematicity in Fe$_{1.11}$Se, as schematically illustrated in Fig.~\ref{fig:3}(a). At low Fe$_2$ concentrations, strong $n$-mer magnetic fluctuations persist in Fe$_{1+\delta}$Se. Within the spin-driven picture, thermal and quantum fluctuations mix the nearly degenerate staggered dimer and trimer configurations, suppressing long-range magnetic order while their common antiferromagnetic correlation axis preserves the $C_2$ spin anisotropy and hence induces the nematic phase \cite{ref54}. As the Fe$_2$ concentration increases, however, a subset of the initially co-oriented spin dimers is locally rotated by 90$^\circ$ around the interstitial Fe atoms, accessing the mixed-dimer state. These reoriented dimers are also spatially disordered due to randomly distributed Fe$_2$ atoms. Their spatial averaging weakens the macroscopic $C_2$ anisotropy and tends to restore $C_4$ rotational symmetry, thereby suppressing the nematicity.

In order to confirm this scenario, we performed $6 \times 10^6$ independent random simulations of mixed dimer-0$^\circ$ and dimer-90$^\circ$ configurations on a $256 \times 256$ Fe lattice. The magnetic structure factor was calculated as
\begin{equation}
	W(\bm{q}) = \frac{1}{N} \sum_{i,j} \langle \bm{S}_i \cdot \bm{S}_j \rangle_{\mathrm{conf}} e^{i\bm{q}\cdot(\bm{r}_i - \bm{r}_j)}.
	\label{eq:Wq}
\end{equation}
Compared with the sharp $q_x = \pm \pi/2$ peaks of the long-range dimer AFM state [Figs.~\ref{fig:3}(b) and \ref{fig:3}(c)], the mixed-dimer state shows substantially broadened scattering [Figs.~\ref{fig:3}(b) and \ref{fig:3}(d)], indicating that the long-range dimer state is replaced by short-range dimer correlations. Meanwhile, the $W(\bm{q})$ pattern of the mixed-dimer state [Fig.~\ref{fig:3}(d)] restores the $C_4$ rotational symmetry, consistent with the suppression of nematicity in Fe$_{1.11}$Se \cite{ref45}. Thus, these results suggest that the interstitial-Fe-induced reorientation of Fe spin dimers provides a microscopic link between the magnetic transition and the suppression of nematicity in Fe$_{1.11}$Se, while our simulation results offer characteristic signatures for future neutron-scattering experiments.

\begin{figure*}[t]
	\centering
	\includegraphics[width=0.96\textwidth]{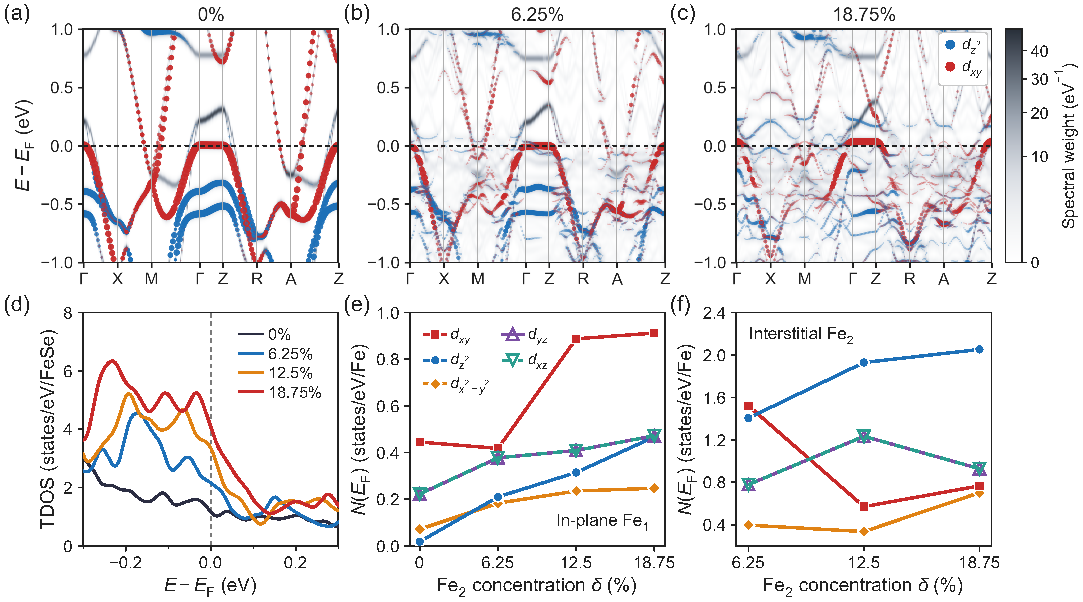}
	\caption{Evolution of the electronic structures and partial density of states (PDOS) with interstitial Fe concentration $\delta$ in Fe$_{1+\delta}$Se. (a)--(c) Unfolded band structures for $\delta = 0$, 0.0625, and 0.1875, respectively. The background color intensity represents the total unfolded spectral weight. Blue and red markers denote the $d_{z^2}$ and $d_{xy}$ contributions of in-plane Fe atoms. (d) Total density of states (TDOS) for $\delta = 0$, 0.0625, 0.1250, and 0.1875, normalized to one FeSe formula unit. Orbital-resolved partial density of states (PDOS) of (e) in-plane Fe atoms and (f) interstitial Fe atoms at $E_{\mathrm{F}}$.}
	\label{fig:4}
\end{figure*}

To investigate how interstitial Fe concentration affects the electronic structures of Fe$_{1+\delta}$Se, we further calculated the unfolded band structures and densities of states at several interstitial Fe concentrations. With increasing Fe$_2$ concentration, the hole pocket at the $\Gamma$ point progressively shifts to lower energy [Figs.~\ref{fig:4}(a)--\ref{fig:4}(c)], indicating electron doping of FeSe layers induced by interstitial Fe. The $d_{z^2}$-derived bands, initially located at 0.35 eV below the Fermi level ($E_{\mathrm{F}}$), move gradually toward $E_{\mathrm{F}}$. Strain-induced tuning of the $d_{z^2}$ band toward $E_{\mathrm{F}}$ has recently been shown to enhance the superconducting gap in monolayer FeSe/STO through strengthened electronic correlations and subsequent $d_{z^2}$--$d_{xy}$ hybridization \cite{ref58,ref59}. Regarding the density of states (DOS), the total DOS increases monotonically with Fe$_2$ doping [Fig.~\ref{fig:4}(d)], but the partial DOS reveals that this enhancement is orbital-selective. As the Fe$_2$ concentration increases from 0\% to 18.75\%, the in-plane Fe$_1$ $d_{xy}$ orbital first decreases slightly and then increases sharply, while the other $d$ orbitals increase gradually [Fig.~\ref{fig:4}(e)]. Although the Fe$_1$ $d_{z^2}$ contribution near $E_{\mathrm{F}}$ is negligible in pristine FeSe, it becomes pronounced with increasing interstitial Fe$_2$ content. By contrast, the $3d$ states of the interstitial Fe$_2$ atom are highly localized and are dominated by $d_{z^2}$ near $E_{\mathrm{F}}$ [Fig.~\ref{fig:4}(f)]. Increasing Fe$_2$ incorporation produces coincident $d_{xy}$ and $d_{z^2}$ peaks just below $E_{\mathrm{F}}$ in the Fe$_1$ PDOS (Fig.~\ref{fig:C1}), indicating enhanced $d_{xy}$--$d_{z^2}$ orbital hybridization. Together with the pronounced $d_{xy}$ enhancement and the emergent $d_{z^2}$ weight near $E_{\mathrm{F}}$, these features establish the orbital-selective reconstruction of the electronic structure by interstitial Fe$_2$. Because the $d_{xy}$ orbital \cite{ref60,ref61,ref62,ref63} and the upward shift of the $d_{z^2}$ band and its hybridization with $d_{xy}$ \cite{ref58,ref59} have been implicated in FeSe-based superconductivity, we propose that this interstitial-Fe-driven orbital reconstruction accounts in part for the enhanced $T_{\mathrm{c}}$ observed in Fe$_{1.11}$Se \cite{ref45}.

\section{Discussion and Summary}

Interstitial Fe in Fe$_{1+\delta}$Se acts as more than a conventional pair-breaking impurity. Its effects are strongly concentration-dependent, inducing electron doping, modifying competing antiferromagnetic states, and driving an orbital-selective reconstruction of the low-energy electronic structure. Together, these intertwined effects naturally explain the contrasting superconducting behaviors observed in Fe$_{1.03}$Se and Fe$_{1.11}$Se. Superconductivity in bulk FeSe is highly sensitive to disorder, where slight stoichiometric deviations or dilute Cu/Co substitution at the Fe site markedly suppress $T_{\mathrm{c}}$ \cite{ref64,ref65}. In Fe$_{1.03}$Se, the pair-breaking effect of interstitial Fe likely dominates over its electron-doping contribution \cite{ref35}, consistent with the detrimental role of interstitial Fe reported in FeTe/STO films \cite{ref40,ref41}. In contrast, elevated interstitial Fe concentrations offer two cooperative effects. On the one hand, increased interstitial Fe donates additional electrons into the FeSe layers, favoring a higher $T_{\mathrm{c}}$ analogous to K-doped FeSe films ($\sim$40 K) \cite{ref21,ref22} and THA$^+$ intercalated FeSe ($\sim$42 K) \cite{ref66}. On the other hand, our calculations reveal pronounced magnetic competition at a doping level around 16\%, accompanied by the suppression of nematic order. This strongly suggests an optimal interstitial Fe concentration where enhanced spin fluctuations mediate superconducting pairing, with the theoretical optimum close to the experimental value ($\sim$11\% in Fe$_{1.11}$Se). At high Fe$_2$ occupancies, the Fermi surface is reconstructed with enhanced $d_{xy}$ and $d_{z^2}$ spectral weights near $E_{\mathrm{F}}$. Since increased $d_{z^2}$ spectral weight at $E_{\mathrm{F}}$ signals enhanced electronic correlations and promotes hybridization between the $d_{z^2}$ and $d_{xy}$ bands, shifting this deep-lying band toward $E_{\mathrm{F}}$ via tip-induced local tensile strain has been proposed as an effective band-engineering strategy to elevate $T_{\mathrm{c}}$ in monolayer FeSe/STO \cite{ref58,ref59}. In contrast to such nanoscale interfacial strain tuning, interstitial Fe$_2$ provides an alternative, bulk-accessible route to $d_{z^2}$ band engineering, whereby the enhanced $d_{xy}$ and $d_{z^2}$ orbital contributions may cooperate to drive the high-$T_{\mathrm{c}}$ state at high Fe$_2$ doping. Overall, superconductivity in heavily doped Fe$_{1+\delta}$Se emerges from a delicate balance among charge doping, magnetic fluctuations, and orbital-selective correlation effects. Mapping the $T_{\mathrm{c}}$--$\delta$ phase diagram over a broader interstitial Fe concentration range represents a critical direction for future studies to establish a unified framework for engineering superconductivity in iron-based superconductors.

The pronounced thermosensitivity of Fe$_{1.11}$Se \cite{ref45} suggests that its 30-K superconducting state relies on a metastable configuration of interstitial Fe, rather than merely the average Fe content. Upon annealing at 400~$^\circ$C, the onset transition temperature $T_{\mathrm{c}}^{\mathrm{onset}}$ drops sharply from 30.4 K to 9.6 K \cite{ref45}, approaching the value of stoichiometric FeSe. This suppression likely originates from structural relaxation, redistribution, or clustering of interstitial Fe$_2$, potentially accompanied by compositional or magnetic inhomogeneity. Analogous studies in Fe(Te,Se) systems indicate that interstitial Fe can become mobile, diffusing from the bulk to the surface where it is oxidized or incorporated into Fe-rich secondary phases such as Fe$_2$O$_3$ or FeTe$_2$ \cite{ref39,ref67,ref68}. Such thermally induced restructuring may disrupt the delicate configuration-dependent balance among electron doping, magnetic fluctuations, and the $d_{xy}$ and $d_{z^2}$ orbital weights as identified in our calculations, thereby destabilizing the high-$T_{\mathrm{c}}$ state. We propose that future experiments directly measure the occupancy of Fe$_2$ sites, nanoscale phase distribution, and magnetic correlations before and after 400~$^\circ$C annealing to test these hypotheses and identify the dominant mechanism.

In summary, we have investigated the electronic and magnetic properties of Fe$_{1+\delta}$Se at $\delta = 0$, 0.0625, 0.1250, and 0.1875 by using density functional theory calculations and an effective Heisenberg spin model. Our results indicate pronounced AFM fluctuations near an interstitial Fe$_2$ concentration of approximately 16\%. In this regime, the lowest-energy magnetic states, including the dimer AFM state and a randomly mixed state of two orthogonal Fe dimer spins, are almost energetically degenerate, which suppresses the macroscopic $C_2$ anisotropy and the nematic order in pristine FeSe. The PDOS calculations further reveal an orbital-selective reconstruction of the low-energy electronic structure. Interstitial Fe strongly boosts the $d_{xy}$ weight of in-plane Fe atoms near $E_{\mathrm{F}}$ and contributes appreciable $d_{z^2}$ spectral weight, which is absent in pristine FeSe. These results suggest that the high-$T_{\mathrm{c}}$ superconductivity in Fe$_{1.11}$Se is closely linked to the interstitial-Fe-induced reconstruction of the low-energy electronic structure and magnetic transition. Our work not only provides insights into the high-$T_{\mathrm{c}}$ superconductivity in Fe$_{1+\delta}$Se with a large amount of interstitial Fe, but also establishes a paradigm that enables rapid searching for low-energy magnetic configurations.

\begin{acknowledgments}
We thank Jian-Gang Guo and Han-Bin Lv for helpful communications. K.L. was supported by the National Key R\&D Program of China (Grants No. 2022YFA1403103 and No. 2017YFA0302903). Z.L. was supported by the National Key R\&D Program of China (Grant No. 2024YFA1408601) and the National Natural Science Foundation of China (Grant No. 12434009). J.J. was supported by the Qiushi Academic Project of Renmin University of China (No. RUC26QSDL068). Computational resources have been provided by the Physical Laboratory of High Performance Computing at Renmin University of China.
\end{acknowledgments}

\section*{Data Availability}

The data that support the findings of this article are available from the corresponding authors upon reasonable request.

\appendix
\renewcommand{\thefigure}{\Alph{section}\arabic{figure}}
\renewcommand{\theHfigure}{\Alph{section}\arabic{figure}}
\renewcommand{\thetable}{\Alph{section}\arabic{table}}
\renewcommand{\theHtable}{\Alph{section}\arabic{table}}

\section{Magnetic Configurations}\label{app:A}
\setcounter{figure}{0}
\setcounter{table}{0}

\begin{figure}[!htb]
	\centering
	\includegraphics[width=0.75\columnwidth]{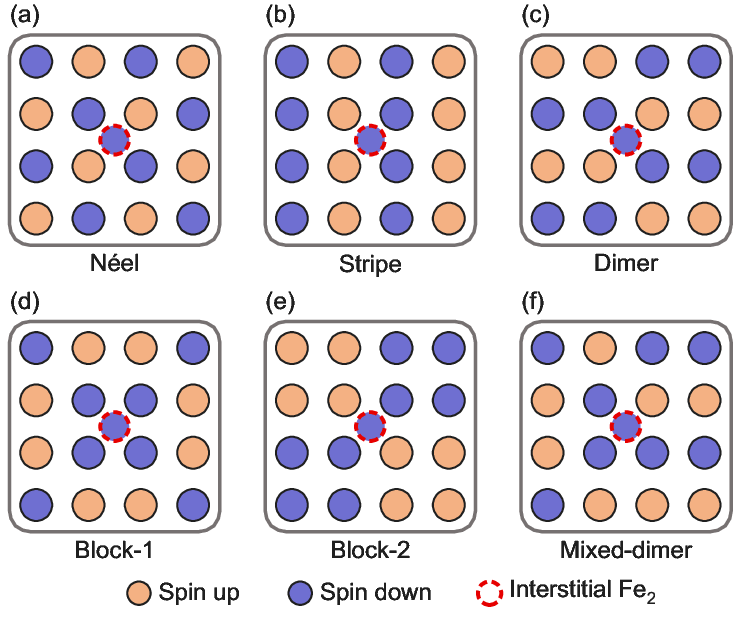}
	\caption{Spin configurations of six typical AFM states for Fe$_{1.0625}$Se ($\delta = 0.0625$): (a) N\'eel, (b) Stripe, (c) Dimer, (d) Block-1, (e) Block-2, and (f) Mixed-dimer AFM states. Peach and violet circles denote spin-up and spin-down Fe atoms, respectively, and the red dashed outline marks the interstitial Fe$_2$ atom.}
	\label{fig:A1}
\end{figure}

Figure~\ref{fig:A1} shows six typical magnetic configurations of Fe$_{1+\delta}$Se (illustrated at $\delta = 0.0625$) in a $2\sqrt{2}\times 2\sqrt{2}\times 1$ supercell. The relative energies of the five representative AFM states (with Block-1 representing the block order) with respect to the dimer AFM state are summarized in Table~\ref{tab:A1}, while Block-2 at $\delta = 0.0625$ has a relative energy of 61.95~meV/Fe.

\begin{table}[!htb]
	\caption{Relative DFT energies (in units of meV/Fe) of the considered magnetic states with respect to the dimer state at different interstitial-Fe concentrations $\delta$. Here, NM denotes the nonmagnetic state.}
	\label{tab:A1}
	\begin{ruledtabular}
		\begin{tabular}{lcccc}
			$\delta$ & 0.00\% & 6.25\% & 12.50\% & 18.75\% \\
			\colrule
			N\'eel       & 45.05 & 39.35  & 37.15  & 34.19  \\
			Stripe       &  9.84 &  7.73  &  7.55  &  3.55  \\
			Dimer        &  0.00 &  0.00  &  0.00  &  0.00  \\
			Block        & 83.68 & 47.36  & 50.42  & 12.59  \\
			Mixed-dimer  & 26.63 & 16.41  &  8.02  & $-6.00$ \\
			NM           & 97.99 & 153.19 & 189.51 & 214.57 \\
		\end{tabular}
	\end{ruledtabular}
\end{table}

\section{Spin Model Analysis}\label{app:B}
\setcounter{figure}{0}
\setcounter{table}{0}

\begin{table*}[t]
	\caption{Heisenberg-model energy expressions for five AFM configurations at different interstitial-Fe concentrations. Here, $C_i$ denotes the corresponding reference energies.}
	\label{tab:B1}
	\begin{ruledtabular}
		\begin{tabular}{lcccc}
			$\delta$ & 0.00\% & 6.25\% & 12.50\% & 18.75\% \\
			\colrule
			N\'eel      & $C_0 - 64(J_1 - J_2 - J_3)$ & $C_1 - 64(J_1 - J_2 - J_3)$         & $C_2 - 64(J_1 - J_2 - J_3)$         & $C_3 - 64(J_1 - J_2 - J_3)$ \\
			Stripe      & $C_0 - 64(J_2 - J_3)$       & $C_1 - 64(J_2 - J_3)$               & $C_2 - 64(J_2 - J_3)$               & $C_3 - 64(J_2 - J_3)$ \\
			Dimer       & $C_0 - 32J_1$               & $C_1 - 32J_1$                       & $C_2 - 32J_1$                       & $C_3 - 32J_1$ \\
			Block       & $C_0 - 64J_3$               & $C_1 - 64J_3 + 8J^*$                & $C_2 - 64J_3 + 16J^*$               & $C_3 - 64J_3 + 24J^*$ \\
			Mixed-dimer & $C_0 - 16(J_1 + J_2)$       & $C_1 - 16(J_1 + J_2) + 4J^*$        & $C_2 - 16(J_1 + J_2) + 8J^*$        & $C_3 - 16(J_1 + J_2) + 12J^*$ \\
		\end{tabular}
	\end{ruledtabular}
\end{table*}

As discussed in the main text, the modulation of magnetic interactions in Fe$_{1+\delta}$Se by interstitial Fe can be rationalized within an effective Heisenberg spin model incorporating the exchange interactions $J_1$, $J_2$, $J_3$, and $J^*$:
\begin{equation}
	H = \sum_{n=1}^{3} J_n \sum_{\langle i,j \rangle_n} \bm{S}_i \cdot \bm{S}_j + J^* \sum_{\langle \mu,i \rangle} \bm{S}_\mu \cdot \bm{S}_i.
	\label{eq:H}
\end{equation}
Here, $\bm{S}_i$ and $\bm{S}_j$ represent the local magnetic moments of in-plane Fe$_1$, while $\bm{S}_\mu$ is that of interstitial Fe$_2$.

\begin{figure}[!htb]
	\centering
	\includegraphics[width=0.96\columnwidth]{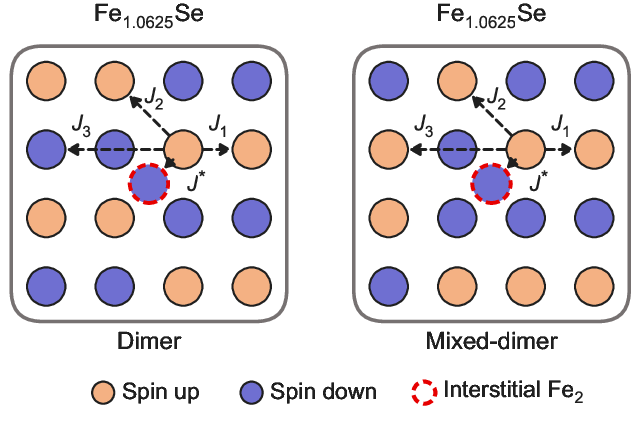}
	\caption{Schematic magnetic configurations and exchange interactions for the dimer (left) and mixed-dimer (right) AFM states of Fe$_{1.0625}$Se.}
	\label{fig:B1}
\end{figure}

Figure~\ref{fig:B1} shows the schematic magnetic configurations and exchange interactions for the dimer AFM and mixed-dimer AFM states. A key distinction is that the mixed-dimer configuration contains two inequivalent Fe$_2$ sites: one where the four neighboring Fe$_1$ atoms form a two-up/two-down spin environment, and the other with a three-up/one-down (or vice versa) spin environment. Because the fitted $J^*$ is negative (Table~\ref{tab:1}), the Fe$_2$ spin favors ferromagnetic alignment with the surrounding Fe$_1$ spins. The exchange contributions largely cancel at the two-up/two-down site, whereas the three-up/one-down environment produces a net exchange field and lowers the Fe$_1$--Fe$_2$ exchange energy. Consequently, as the Fe$_2$ concentration increases and the second type of interstitial Fe$_2$ site is occupied, the mixed-dimer state can become energetically more favorable than the dimer AFM state, driving a magnetic transition.

Table~\ref{tab:B1} summarizes the energy expressions for the five magnetic configurations at various Fe$_2$ concentrations, as derived from the effective Heisenberg model. Among these configurations, only the block and mixed-dimer AFM states contain finite contributions from $J^*$, whereas the energies of the other magnetic states depend solely on $J_1$, $J_2$, and $J_3$. Because $J^* < 0$ and the number of Fe$_1$--Fe$_2$ exchange interactions increases with Fe$_2$ concentration, increasing the interstitial-Fe$_2$ content preferentially lowers the energies of the block and mixed-dimer AFM configurations [Fig.~\ref{fig:2}(d)]. We also note that the energy of the stripe AFM state decreases monotonically relative to the dimer AFM state with increasing Fe$_2$ concentration [Fig.~\ref{fig:2}(d)]. Within the present $J_1$-$J_2$-$J_3$-$J^*$ model, their energy difference is governed by the in-plane exchange combination $J_1 - 2J_2 + 2J_3$ (Table~\ref{tab:B1}), which decreases noticeably at high Fe$_2$ doping as $J_1$ is reduced more strongly than $J_2$ and $J_3$ (Table~\ref{tab:1}). Physically, this trend may originate from the modification of the in-plane exchange interactions ($J_1$, $J_2$, and $J_3$) induced by interstitial-Fe$_2$ electron doping and local structural distortions, as well as possible higher-order spin interactions not included in our $J_1$-$J_2$-$J_3$-$J^*$ model. A systematic separation of these contributions is beyond the scope of the present work.

\begin{figure}[!htb]
	\centering
	\includegraphics[width=0.92\columnwidth]{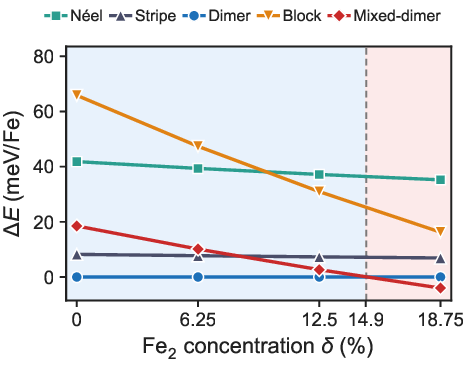}
	\caption{Relative energies (in units of meV/Fe, referenced to the dimer AFM state) of the N\'eel, stripe, dimer, block, and mixed-dimer states as functions of interstitial Fe$_2$ concentration $\delta$, predicted by the initial fixed-$J$ Heisenberg model parameterized from five AFM states (including block states) at $\delta = 0.0625$ ($J_1 = 45.42$, $J_2 = 26.91$, $J_3 = 6.25$, and $J^* = -31.01$~meV/$S^2$). The vertical dashed line marks the predicted dimer-to-mixed-dimer transition near $\delta_{\mathrm{c}} \approx 14.9\%$.}
	\label{fig:B2}
\end{figure}

For the initial parameterization at $\delta = 0.0625$, combining the N\'eel, stripe, dimer, and Block-1 states (Table~\ref{tab:B1}) with the inequivalent Block-2 configuration [Fig.~\ref{fig:A1}(e), $E = C_1 - 64J_3$, relative energy 61.95~meV/Fe] uniquely yields $J_1 = 45.42$, $J_2 = 26.91$, $J_3 = 6.25$, and $J^* = -31.01$~meV/$S^2$. Using these fixed initial exchange parameters across all $\delta$ values predicts the dimer-to-mixed-dimer transition near $\delta_{\mathrm{c}} \approx 0.15$ (Fig.~\ref{fig:B2}), in close agreement with the DFT results.

\begin{figure}[tbp]
	\centering
	\includegraphics[width=0.94\columnwidth]{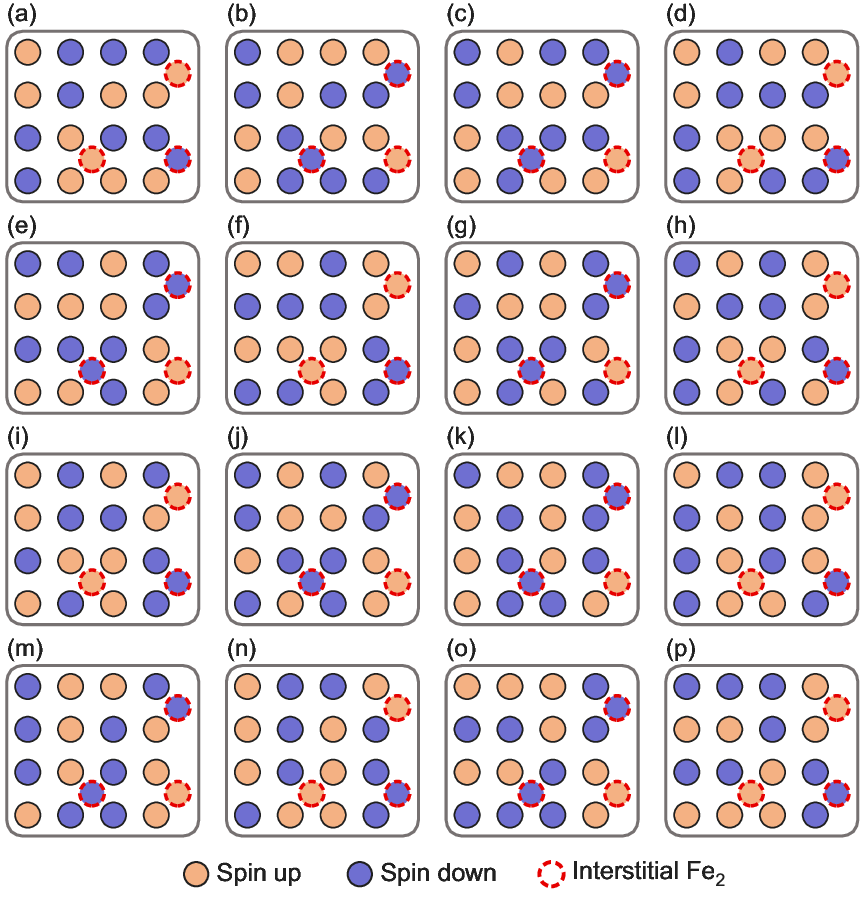}
	\caption{Sixteen degenerate AFM configurations of Fe$_{1+\delta}$Se with energies lower than that of the dimer AFM state at an interstitial-Fe concentration of 18.75\%. Peach and violet circles denote spin-up and spin-down Fe atoms, respectively, while the red dashed outline marks the three interstitial Fe$_2$ sites.}
	\label{fig:B3}
\end{figure}

\section{Orbital-Resolved Partial Density of States}\label{app:C}
\setcounter{figure}{0}
\setcounter{table}{0}

\begin{figure}[!htb]
	\centering
	\includegraphics[width=0.92\columnwidth]{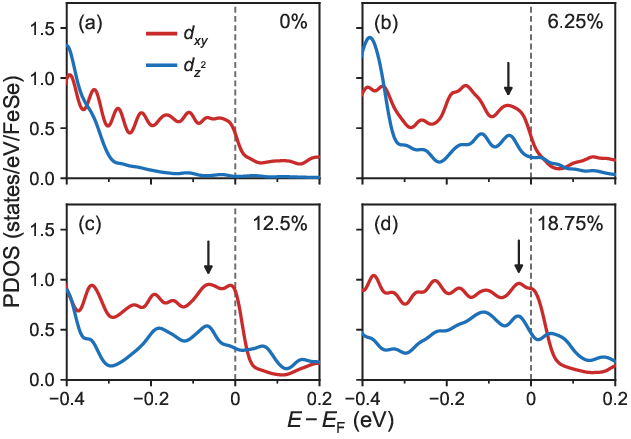}
	\caption{Orbital-resolved partial density of states (PDOS) of the $d_{xy}$ (red) and $d_{z^2}$ (blue) orbitals for in-plane Fe$_1$ atoms in Fe$_{1+\delta}$Se at interstitial Fe$_2$ concentrations of (a) 0\%, (b) 6.25\%, (c) 12.5\%, and (d) 18.75\%. The black arrows indicate the energy-aligned peaks of the $d_{xy}$ and $d_{z^2}$ states near $E_{\mathrm{F}}$.}
	\label{fig:C1}
\end{figure}

Figure~\ref{fig:C1} shows the orbital-resolved partial density of states (PDOS) of the $d_{xy}$ and $d_{z^2}$ orbitals for the in-plane Fe$_1$ atoms at interstitial Fe$_2$ concentrations from 0\% to 18.75\%. While the $d_{z^2}$ weight near $E_{\mathrm{F}}$ is negligible in pristine FeSe [Fig.~\ref{fig:C1}(a)], increasing Fe$_2$ incorporation enhances both the $d_{xy}$ and $d_{z^2}$ spectral weights near $E_{\mathrm{F}}$ [Figs.~\ref{fig:C1}(b)--\ref{fig:C1}(d)]. In particular, energy-aligned peaks of the $d_{xy}$ and $d_{z^2}$ states emerge just below $E_{\mathrm{F}}$ (marked by black arrows), indicating enhanced $d_{xy}$--$d_{z^2}$ orbital hybridization.

\FloatBarrier

\end{document}